# Trade-off Experiments in Efficient Blind Video Quality Assessment: An Analysis on Sampling Strategies across CPU and GPU

Hong, Sungman
*Innowireless*
*Sungman.hong@innowireless.com*

## Abstract

*Currently, video data dominates mobile internet traffic. Aided by AI, promoting active research in Blind Video Quality Assessment (BVQA) for evaluating received video quality without the original video. However, AI methodologies using CNN employ all frames to maximize their predictive accuracy, may encounter long prediction times, hindering real-time applications like streaming services. This study explores accuracy and time trade-offs using frame sampling strategies across varying frame sampling cycles. We introduce the "Efficient BVQA coefficient" to gauge the balance between performance and time reduction, identifying optimal sampling points on both CPU and GPU with their characteristics. Our findings elucidate the impact of frame sampling strategies on BVQA's accuracy and computational time, paving the way for developing more efficient BVQA methodologies.*

## 1. Introduction

Currently, video data constitutes a major portion of both wired and wireless internet traffic, compared to audio and text data and its proportion of the overall internet traffic is projected to increase over the time [1]. This trend amplifies the importance of research aimed at evaluating the video quality.

Typically, video quality is defined by the Mean Opinion Score (MOS), ranging from 1 to 5, where a higher score indicates superior quality.

However, the methodology for human evaluation of video quality has not been algorithmically clarified, thus relying predominantly on Full-reference Video Quality Assessment (FR VQA) which requires both the transmitted and received videos for received video quality prediction.

The recent advancements in artificial intelligence (AI) have promoted research in Blind Video Quality Assessment (BVQA) which enables the evaluation of received video data quality without the need for original videos [2].

Most of these AI-based methodologies employ Convolutional Neural Network (CNN) and utilize all frames as input to get optimal predictive performance [3]. However, this approach often results in elongated prediction times especially when utilizing a CPU, posing a challenge for real-time applications such as streaming services.

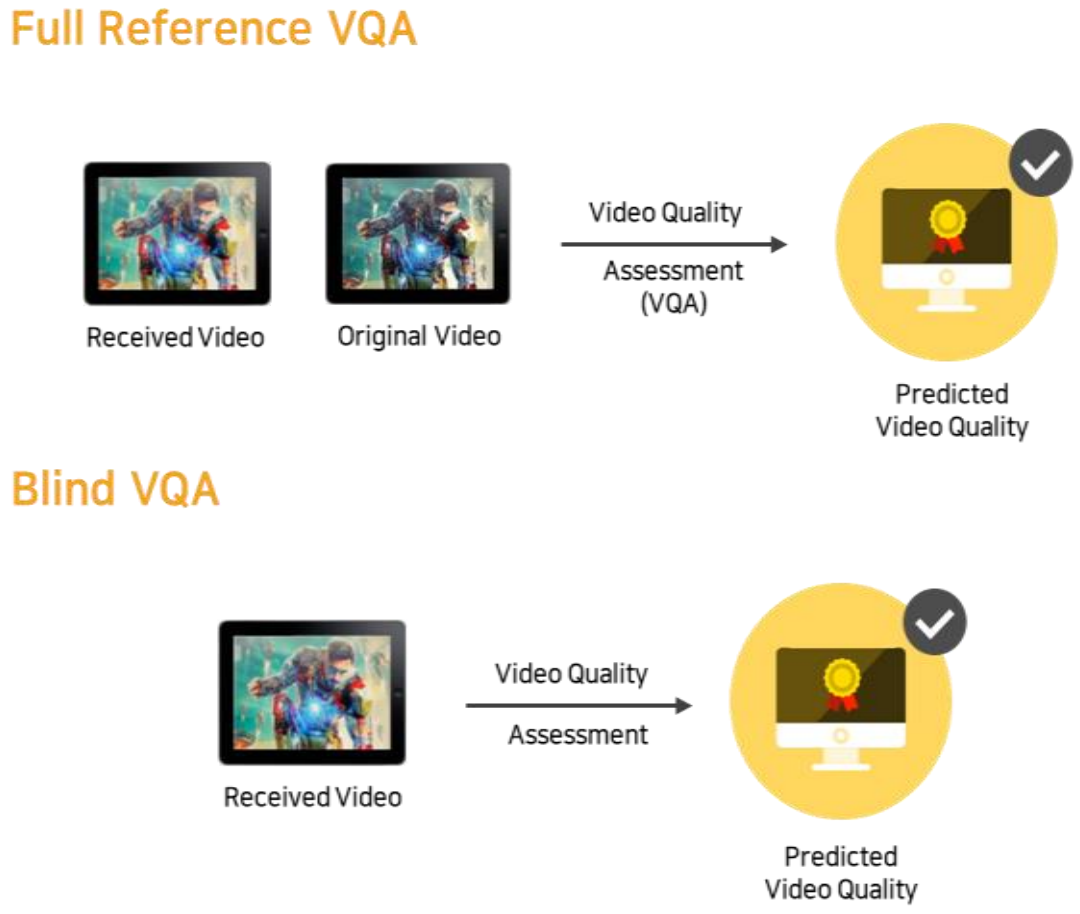

**Figure 1: Existing two VQAs**

**Table 2: Typical MOS table**

| MOS value | Label |
| --- | --- |
| 5 | Excellent |
| 4 | Good |
| 3 | Fair |
| 2 | Poor |
| 1 | Bad |

This paper analyzes the trade-offs between predictive performance and prediction time through the employment of frame sampling strategies. Specifically, frame sampling strategies involve using selected frames acquired at certain intervals as input to the CNN, instead of using all frames.

This study analysis the trends of predictive performance degradation and time reduction across various frame sampling strategies, distinguishing the variations between CPU and GPU.

Specifically, this study references the CNN-based technique, VSFA [3], from existing BVQA methodologies, observing and comparing the trends of performance degradation and time reduction by employing frame sampling strategies instead of the all-frame strategy used by the original authors, on both CPU and GPU.

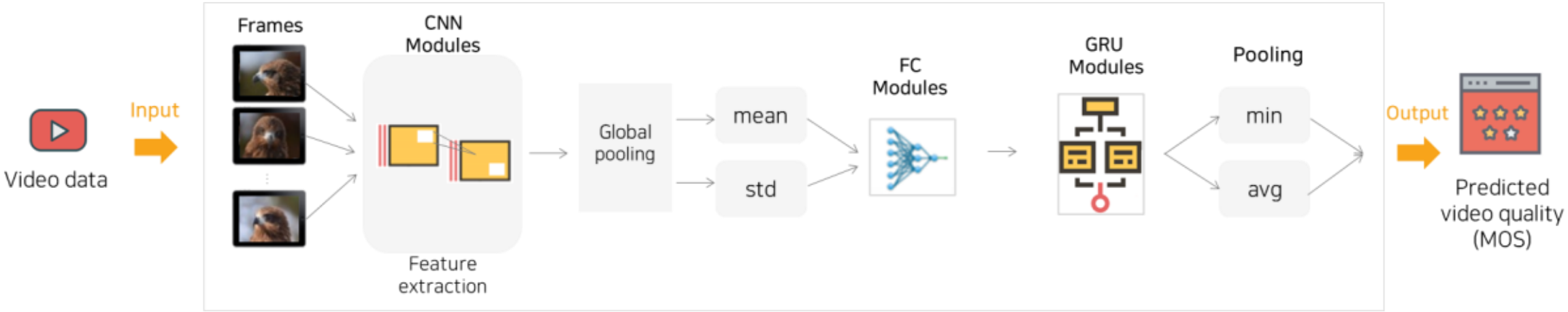

**Figure2: The brief and overall framework explanation of the VSFA algorithms.**

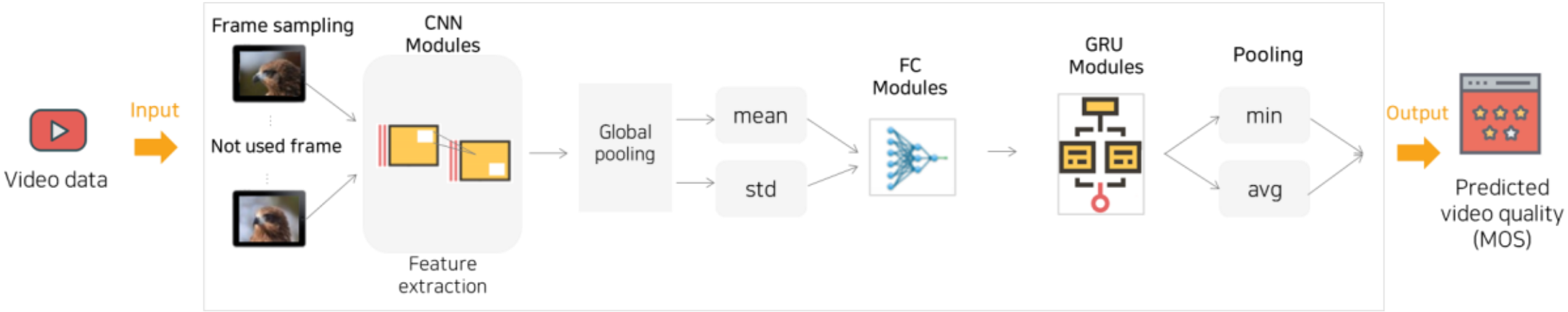

**Figure3: The brief and overall framework explanation of the VSFA algorithms with frame sampling strategy.**

## 2. Literature Review

Recently, an algorithm named VSFA has been unveiled within the realm of CNN-based Blind VQA techniques.

This algorithm leverages all frames of video data to extract features using CNN modules pre-trained on ImageNet, like ResNet50.

Subsequently, a Global pooling layer is employed to derive the global mean and global standard deviation (std).

The obtained global mean and global std values from each frame are channeled through a fully connected (FC) module, reaching a Gated Recurrent Unit (GRU) module.

Upon the output of the GRU module, additional minimum and average pooling, named subjective inspired layers, are applied to predict the final quality of the video [3].

The VSFA algorithm demonstrated superior performance in terms of Spearman's rank correlation coefficient (SROCC) and other metrics on the academically acknowledged KoNViD-1k dataset, compared to existing FR VQA techniques like Blind Image Spatial Quality Evaluator (BRISQUE) and Naturalness Image Quality Evaluator (NIQE). For a more detailed operation of the VSFA algorithm, please refer to the original paper [3].

## 3. Methodology

While the VSFA algorithm achieved superior SROCC performance on the KoNViD-1k dataset [4] using received videos only, as compared to existing Full-Reference Video Quality Assessment (FR VQA) methods like BRISQUE and NIQE, it still utilizes all frames as input to the CNN.

In real-time streaming services, it's imperative to achieve quality prediction within the video playback time.

However, in environments lacking a GPU or with insufficient GPU specifications, using all frames may exceed the video playback time for quality prediction.

To address this, we propose a frame sampling strategy. The suggested frame sampling strategy defines a certain cycle and utilizing frames corresponding to this cycle as input to the CNN.

For example, with a cycle of 4, it uses the first, 5-th, and 9-th frames, continuing this sampling till the last frame.

This method can significantly reduce the number of operations inputted to the CNN in the VSFA algorithm and could save prediction time in GPU-absent or low-spec GPU environments.

At this paper, we define the Efficient BVQA coefficient. Efficient BVQA coefficient is defined as "Reduction rate of prediction time / reduction rate of prediction performance (e.g., SROCC)”

The Efficient BVQA coefficient, aiming to find the frame sampling strategy that achieve optimal trade-off between prediction performance and prediction time.

## 4. Experimental Results

Referring to Figure 3, We applied the Frame sampling strategy on VSFA algorithm. The changes in SROCC and prediction time per frame sampling interval were analyzed in Table 2 and Table 3.

The PC environment we are utilizing is “Intel(R) Xeon(R) Platinum 8280” for CPU and “NVIDIA A100 40G” for GPU.

The KoNViD-1k was employed as the training VSFA algorithms, with the ratio of training, validation, and test data at 0.6:0.2:0.2 respectively.

**Table 2: Change in SROCC on the test data set according to Frame Sampling Interval.**

| Frame sampling interval | SROCC (test) | SROCC decrease (test) |
|---|---|---|
| 1 | 0.7553 | 0 |
| 2 | 0.7541 | 0.16 |
| 4 | 0.7538 | 0.20 |
| 8 | 0.7511 | 0.57 |
| 16 | 0.7495 | 0.77 |
| 32 | 0.7483 | 0.93 |
| 64 | 0.7245 | 4.08 |
| 128 | 0.7191 | 4.79 |

**Table 3: Change in prediction time according to the frame sampling interval. Cases exceeding the video playback time (8 seconds) are highlighted in bold.**

| Frame sampling interval | Prediction time (secs) | |
|---|---|---|
| | GPU | CPU |
| 1 | 5.70 secs | **44.73 secs** |
| 2 | 4.77 secs | **24.45 secs** |
| 4 | 4.02 secs | **13.68 secs** |
| 8 | 3.74 secs | **8.68 secs** |
| 16 | 3.65 secs | 6.07 secs |
| 32 | 3.54 secs | 4.82 secs |
| 64 | 3.49 secs | 4.08 secs |
| 128 | 3.47 secs | 3.69 secs |

**Table4: Efficient BVQA Coefficient According to Frame Sampling Interval. Cases where the prediction time is within the video playback time and have the highest Efficient BVQA coefficient are highlighted in bold.**

| Frame sampling interval | Efficient BVQA Coefficient | |
|---|---|---|
| | GPU | CPU |
| 2 | 0.77 | 2.15 |
| 4 | **1.11** | 2.62 |
| 8 | 0.45 | 1.06 |
| 16 | 0.35 | **0.84** |
| 32 | 0.30 | 0.72 |
| 64 | 0.07 | 0.16 |
| 128 | 0.06 | 0.14 |

The Efficient BVQA Coefficient can be interpreted as a coefficient indicating the relative improvement in prediction time attainable while minimizing the loss in SROCC performance, based on the test data.

Selecting the instance where this value is maximized suggests an optimization of the trade-off between prediction performance and prediction time when applying the frame sampling strategy.

Additionally considering the scenario of predicting the quality of received videos in real-time during streaming services, in this paper, a condition is appended that the Efficient BVQA Coefficient can be selected only when the prediction time is within the video playback time (8secs for KoNViD-1k [4]).

The optimal Efficient BVQA Coefficient occurs at a frame sampling interval of 4 for both GPU and CPU. This may be attributed to the relatively minimal information loss in the features obtained by CNN up to this interval. Conversely, as the frame sampling interval increases beyond 64, a sharp decline in the Efficient BVQA Coefficient can be observed. Additionally, the Efficient BVQA Coefficient was relatively higher on the CPU compared to the GPU, implying that the time-saving effect through frame sampling strategy could be more pronounced on the CPU than on the GPU.

## 5. Conclusion and future work

In this paper, we analyzed the trade-off between prediction time and accuracy in CNN-based BVQA algorithms by using a sampled frames instead of all frames.

We also introduced the Efficient BVQA Coefficient to analyze the trade-off effect.

The coefficient peaked at similar frame sampling intervals on both GPU and CPU, but the coefficient is higher on the CPU, implying a more significant reduction in prediction time on CPU.

This finding suggests that our approach could improve real-time quality assessment in streaming services, particularly in low-spec GPU or CPU environments.

Our experiments were limited to the KoNViD-1k dataset, indicating a need for broader testing and further research as future work.